\documentclass[a4paper, onecolumn, unpublished]{quantumarticle}
\pdfoutput=1
\usepackage[numbers,sort&compress]{natbib}
\usepackage{amsmath,amssymb,amsfonts,amsthm}
\usepackage{physics}
\usepackage{hyperref}
\usepackage{glossaries}
\glsdisablehyper
\newcommand{\cset}{\mathfrak{W}}
\newacronym{avc}{AVC}{Arbitrarily Varying Channel}
\newacronym{dmc}{DMC}{Discrete Memoryless Channel}
\newacronym{awgn}{AWGN}{Additive White Gaussian Noise}

\newcounter{thm}
\newtheorem{theorem}[thm]{Theorem}
\newtheorem{lemma}[thm]{Lemma}
\newtheorem{proposition}[thm]{Proposition}
\newtheorem{corollary}[thm]{Corollary}
\theoremstyle{definition}

\newtheorem{example}[thm]{Example}
\theoremstyle{remark}
\newtheorem{remark}[thm]{Remark}

\title{Achieving the Thermal-Loss Capacity of Jammed Bosonic Channels with Logarithmic Shared Randomness}
\author{Florian Seitz}
\email{flo.seitz@tum.de}
\author{Janis Nötzel}
\email{janis.noetzel@tum.de}
\affiliation{Emmy-Noether Group Theoretical Quantum Systems Design, Chair of Theoretical Information Technology, TUM School of Computation, Information and Technology, Technical University of Munich, 80333 Munich, Germany}
\date{}
\begin{document}
\maketitle
\begin{abstract}
We ask whether shared randomness preserves the classical capacity of the thermal-loss channel when a jammer controls the quantum state of the environment. In our model, the same passive linear-optical interaction couples one signal mode to one environment mode in each of $k$ channel uses. The jammer may prepare an arbitrary joint state of the environment modes, including states entangled across channel uses, independently of the transmitted message and the random bits shared by the sender and receiver. Whether the thermal-loss capacity remains achievable depends on how the jammer's energy is constrained. We require that, for every $\delta>0$, the probability that the total photon number in the environment is larger than $k(E+\delta)$ vanishes as $k$ grows, uniformly over all admissible jammer states. Under this condition, the sender and receiver can achieve every rate below the thermal-loss capacity at mean environment photon number $E$ per mode by using $O(\log k)$ shared random bits per block to coordinate passive mixing of the signal modes. If the corresponding thermal product state is admissible at every blocklength, we obtain the matching converse. If only the mean total photon number is bounded by $kE$, however, the capacity drops to zero for every $E>0$, even with unlimited shared randomness.
\end{abstract}

\section{Introduction}\label{sec:introduction}

One of the standard communication models in information theory is that of a \gls{dmc}. Upon receiving a letter as an input, this system produces a corresponding output in a potentially random way. It is memoryless between different uses and models human communication in a rather general way, abstracting away all detail about the physical carrier of the information. What is kept, however, is the stochastic nature of communication, which occasionally introduces errors. The independence between different errors, and the absence of any memory, allowed Shannon~\cite{shannon1948mathematical} not only to define the task of communicating over such a channel, but also to derive the fundamental bounds on the number of bits per channel use as a single-letter optimization problem. A second model of particular importance for our work, which originates from Shannon's work~\cite[Part~IV]{shannon1948mathematical} as well, is that of the \gls{awgn} channel, which describes the communication task at the level of signals, each of a finite duration in time, and each subjected independently and identically to the same additive white Gaussian noise. Shannon's work derives the capacity formula for the \gls{awgn} channel as a closed-form expression. The two central assumptions underlying these fundamental models are statistical independence between successive realizations of the noise process and an identical noise distribution for every transmission. 

Shannon's fundamental models and assumptions were subsequently adapted in a multitude of ways, where the directions of interest for this work are the generalization of the noise process and the generalization to quantum systems. With the former approach we account for a lack of information regarding the statistical process, but also for hostile actions such as jamming. With the latter we are able to carve out the system behavior when general quantum states can be used as an attack, or when the receiver is allowed to use the most general quantum methods. At the same time, this approach provides an opportunity to display the value of recently developed technology in the domain of optical information processing. Of particular relevance to this work are passive linear-optical circuits, which play a central role in optical quantum computing~\cite{opticalQuantumComputing}.

In this work, we treat both generalizations at once for optical communication. We show that, under a uniform energy bound in probability at $E$ photons per mode, shared randomness and passive linear optics allow classical communication over a bosonic channel at every rate below the capacity of the thermal-loss channel with mean environment photon number $E$, even if a jammer replaces the thermal environment by non-Gaussian, correlated, or entangled states. This requires only logarithmically many shared random bits in the blocklength.

One of the most established models for a lack of knowledge about the noise process is the so-called \emph{compound channel}, a model that was first described in 1959 in~\cite{bbt1959} and in~\cite{wolfowitz1959simultaneous}, where it was called a \emph{simultaneous channel}. For the case of discrete input/output systems, such a channel is modeled as a set $\cset=\{W_s:s\in S\}$ of channels, each described completely by a conditional probability distribution $w_s(y|x)$. The transmission of $k$ symbols over each individual \gls{dmc} $W_s$ is statistically described by the distribution $w_s^k(y^k|x^k)=w_s(y_k|x_k)\ldots w_s(y_1|x_1)$. The corresponding $k$-block discrete channel can be abbreviated as $W^k_s$. If the index $s\in S$ is assumed unknown, different generalizations are possible: The corresponding \gls{dmc} is $\bar W=|S|^{-1}\sum_sW_s$ and the average channel is $\overline{W^k}=|S|^{-1}\sum_sW_s^k$. The \emph{compound} channel differs from the aforementioned constructions, since it uses a worst-case definition of the lack of knowledge as part of the criterion for successful message transmission: Instead of assigning a uniform distribution to the channel parameters, it requires successful transmission irrespective of the distribution of channel parameters. 

A second and even more extreme case arises when the transmission medium can change in between transmissions. The transmission law is then $w(y^k|s^k, x^k)=w(y_k|s_k,x_k)\ldots w(y_1|s_1,x_1)$ instead. The model can be interpreted as involving a second sender who controls the channel state independently of the communicating parties. In the case where this second sender must be assumed to be of adversarial nature, this type of model is called an \gls{avc} and was introduced in~\cite{blackwell1960capacities}. While we may think of the compound channel as a system where $s$ was chosen and is just not known to the communicating parties, any such assumption has to be dropped in the case of the \gls{avc}. For a compound channel, a capacity-achieving strategy can at times be as simple as sending a series of agreed-upon pilot signals first to let the receiver adapt to the parameter $s$. For the \gls{avc}, any such strategy is doomed to fail due to the high variability. 

Despite the sharp distinction that has to be made between the two models, they are also closely related: After prior work~\cite{blackwell1960capacities} had shown the benefits of random coding, the work~\cite{ahlswede1978} clarified the role of small amounts of shared randomness, also called common randomness (CR), between the sender and receiver: The elimination technique~\cite{ahlswede1978} shows that a small amount of CR suffices. Combined with the robustification technique~\cite{ahlswedeColoring,ahlswedeAVC-SI}, first used together with elimination in~\cite{ahlswedeAVC-SI}, this allows one to construct codes for an \gls{avc} from codes for a corresponding compound channel. For finite $S$, a random permutation of the channel uses, shared between sender and receiver and unknown to the adversary, bounds the expected decoding error for every adversarial sequence by a polynomial factor times the worst-case decoding error over the compound channel.

A very similar universal tool exists for quantum channels. For such systems, all inputs and outputs can in principle be modeled by a Hilbert space. Compound channels of this type were studied in~\cite{bbnCompound,bbnQuantumCompound}. For the corresponding \glspl{avc}, the initial work~\cite{ahlswedeBlinovsky} and later~\cite{abbnQuantumAVC,bjelakovic2012} showed the benefits arising from the use of shared randomness in the case where the jamming attack is restricted to a finite number of possibilities. For jammers using arbitrary (infinitely many) quantum states of a finite-dimensional system as inputs, this step was achieved by Boche, Deppe, N\"otzel, and Winter~\cite{boche2018}, based on the postselection technique derived in~\cite{christandl2009}. Again, random permutations are used between sender and receiver. A de Finetti-type estimate (see also~\cite{lancienWinter}) bounds the resulting expected decoding error against arbitrary joint jammer states by a polynomial factor times the worst-case decoding error against i.i.d.\ jammer inputs. Here, too, logarithmic shared randomness suffices.

When the jammer is restricted to drawing its attacks from a \emph{set}, the corresponding quantum channel is usually denoted $\mathcal N_s$, where $s$ is again a parameter unknown to the sender and receiver. If the parameter stays constant during transmission, the channel is called a \emph{compound} channel, and if it is allowed to vary between transmissions, one speaks of an \gls{avc}. Finite-dimensional quantum systems already model physical degrees of freedom, such as polarization. Once quantum systems are introduced for the sender and receiver, it becomes a natural next step to define the jammer input via physical limitations: While an arbitrary set $S$ could consist of only two distinct choices, the natural way of formulating an attack on the quantum level would involve a physical interaction between an input state prepared by the jammer and one prepared by the sender. A quantum channel $\mathcal N$ then maps the joint input of the sender and the jammer to the receiver's output. The relation between the two descriptions is obtained by setting $\mathcal N_s(\rho)=\mathcal N(\rho\otimes\omega_s)$. For a fixed jammer state $\omega_s$, the input $\omega_s^{\otimes k}$ gives rise to a memoryless channel. Allowing an unknown but fixed choice of $s$ gives rise to a compound channel. In the fully quantum arbitrarily varying model, the jammer may prepare an arbitrary admissible joint state of its $k$ input systems, including states entangled across transmissions. Karumanchi, Mancini, Winter, and Yang~\cite{karumanchi2016} studied quantum communication in this model. Boche et al.~\cite{boche2018} subsequently characterized its random coding capacity for classical communication.

Every classical information transmission system can, when the physical processes transporting the information are modeled at high enough detail, be modeled as a quantum channel. For important systems, such as the \gls{awgn}, a natural way of modeling the corresponding quantum system is via a beam splitter, where the sender and jammer access the two input ports, while the receiver accesses one output port. A more detailed description of the models and their relations is found in~\cite{Banaszek_2020}.  

Recent work~\cite{noetzel2024data,noetzel2025,noetzel2026entanglement,noetzel2026} used this description to study bosonic quantum channels and jamming attacks. In these works, both inputs and the output are infinite-dimensional systems. Our earlier work on symmetrizability showed how physical energy constraints can make the analysis of jamming models tractable~\cite{seitz2025}. For bosonic \glspl{avc}, we established a coding theorem for semi-classical attacks, using a random code with polynomially many realizations; the explicit thermal-capacity formula was conditional on a conjectured entropy inequality~\cite{noetzel2025}. Our work on transmitting correlations under bosonic jamming addresses the complementary task of establishing useful shared resources~\cite{noetzel2026}.

Extending the finite-dimensional approach of~\cite{boche2018} to bosonic systems poses two main problems. The first is that the degree of the polynomial appearing in the de Finetti bound depends explicitly on the dimension of the jammer's input system, which is infinite for a bosonic mode. In~\cite{noetzel2025}, we circumvented this difficulty by combining permutations with phase randomization and exploiting the restrictions imposed on the semi-classical jammer.

The second problem concerns the way in which the jammer's energy is limited. Our benchmark is the classical capacity of the thermal-loss channel~\cite{mariGiovanettiHolevoAdditivity,holevoQuantumCapacity,giovannetti2014}. From the \gls{avc} perspective, this channel corresponds to a jammer that independently prepares the thermal state $S_E$ with mean photon number $E$ in each transmission. A jammer subject only to a mean total photon-number constraint of $kE$ can instead concentrate its energy in the state $S_{kE}\otimes S_0^{\otimes(k-1)}$. By applying an arbitrary passive rotation to this state, the jammer can choose which collective mode carries the thermal noise. We show that for every $E>0$ this freedom rules out every positive rate, even with unlimited shared randomness.

The same phenomenon occurs for the classical Gaussian \gls{avc}, where a jammer bounded only by its average power rules out every positive rate~\cite{hughes1987}. If instead every jamming sequence obeys the power constraint, shared randomness makes positive rates possible~\cite{hughes1987}, and even without it the capacity is positive whenever the sender's power exceeds that of the jammer~\cite{csiszar-narayan}. We therefore bound the jammer's total photon number in probability instead of only its mean. To avoid the dimension dependence in~\cite{boche2018}, we replace random permutations by random passive linear-optical transformations.

We consider bosonic channels in which a fixed passive linear-optical interaction of transmissivity $0<\lambda<1$ couples one sender mode to one environment mode, with the receiver observing one output mode. The jammer knows the code ensemble but chooses the joint state of the $k$ environment modes independently of the transmitted message and the realized CR.

We require that, for every $\delta>0$, the probability that the jammer's total photon number exceeds $k(E+\delta)$ tends to zero as $k$ grows, uniformly over all admissible jammer states. As shown in Section~\ref{sec:examples}, this condition holds for product Gaussian jammers with a per-mode mean photon-number bound of $E$ and also permits non-Gaussian, correlated, and entangled jammer states.

Suppose that this uniform energy condition~\eqref{eq:uniform-energy-in-probability} holds and every codeword has mean total photon number at most $kN_S$. Theorem~\ref{thm:cr-capacity} then shows that every rate below the thermal-loss capacity is achievable using $O(\log k)$ shared random bits per block, with an average decoding error that vanishes uniformly over all admissible jammer states. If, in addition, the jammer family $\mathcal J$ contains the thermal product state $S_E^{\otimes k}$ at every blocklength, we obtain the matching converse and therefore
\begin{align}
    C^{\mathrm{CR}}(\lambda,N_S,\mathcal J)=g\left(\lambda N_S+(1-\lambda)E\right)-g\left((1-\lambda)E\right).
    \notag
\end{align}
Here $g(x):=(x+1)\log_2(x+1)-x\log_2x$ for $x>0$, with $g(0):=0$, is the Gordon function. The right-hand side is the classical capacity of the thermal-loss channel~\cite{giovannetti2014}.

\begin{figure}
    \centering
    \includegraphics[width=\textwidth]{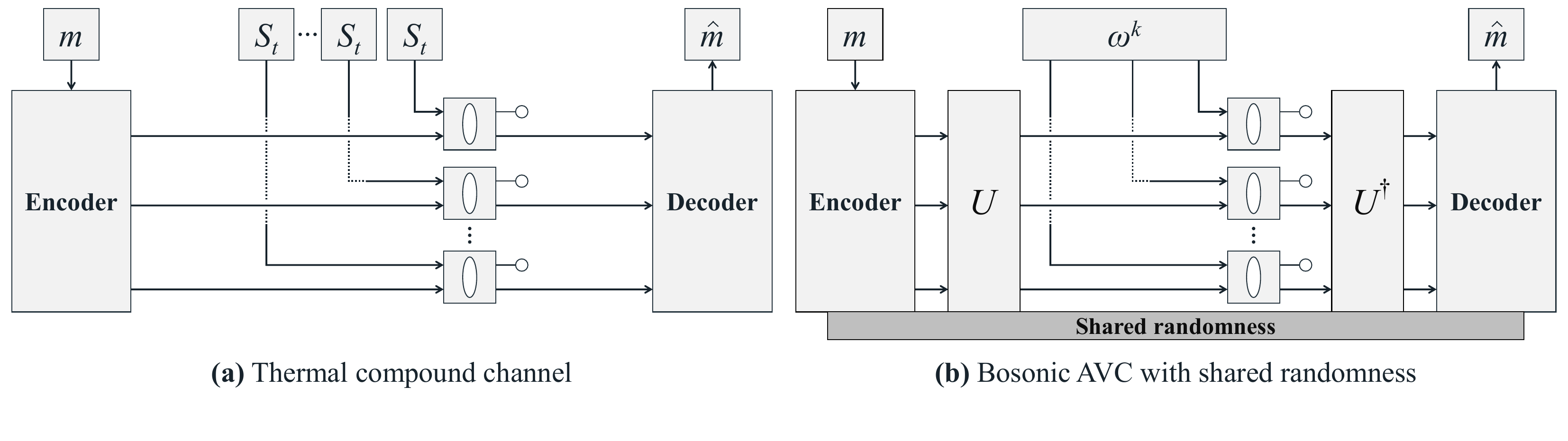}
    \caption{Construction of a code for the bosonic AVC from a code for the thermal compound channel. In both models, a beam splitter of transmissivity $\lambda$ couples each signal mode to one environment mode. (a) The environment modes are prepared independently in the same thermal state $S_t$, with $t$ fixed but unknown to the communicating parties. (b) The jammer may prepare an arbitrary admissible joint state $\omega^k$ of the environment modes. The sender and receiver keep the encoder and decoder from (a) and use shared randomness to coordinate a passive linear-optical transformation $U$ and its inverse $U^\dagger$.}
    \label{fig:compound-avc}
\end{figure}

Figure~\ref{fig:compound-avc} illustrates the central idea of our approach. We start with a code for the thermal compound channel shown in Figure~\ref{fig:compound-avc}(a). For some fixed $\delta>0$, the same encoder and decoder must allow reliable communication for every thermal environment $S_t^{\otimes k}$ with $t\in[0,E+\delta]$. Our goal is to turn this code into one that allows reliable communication against arbitrary joint jammer states satisfying the uniform energy condition.

To achieve this, we combine the code with two passive linear-optical transformations, as shown in Figure~\ref{fig:compound-avc}(b). Using secret common randomness, the sender and receiver select a transformation $U$ of the $k$ modes. The sender applies $U$ after encoding, while the receiver applies $U^\dagger$ before decoding. These two operations have the same effect as applying $U^\dagger$ to the environment modes alone. Since every thermal product state $S_t^{\otimes k}$ is invariant under passive linear-optical transformations, the decoding error of the original code is unchanged for these states. For a general jammer state $\omega^k$, the sender and receiver thereby randomize the state of the environment without having access to it.

This randomization plays the role of random permutations in the finite-dimensional reduction of~\cite{boche2018}. To establish its effectiveness in the bosonic setting, we build on postselection techniques~\cite{christandl2009} and the work of Leverrier and Cerf~\cite{leverrier2009,leverrier2017,leverrier2018}. Averaging over passive linear-optical transformations reduces the analysis to maximally mixed states on subspaces of fixed total photon number. For $n\leq k(E+\delta)$, the decoding error against the maximally mixed state on the $n$-photon subspace is at most $O(\sqrt{k})$ times the error against the thermal product state $S_{\frac{n}{k}}^{\otimes k}$, for which the compound code has exponentially small error. Larger photon numbers occur only with vanishing probability by the uniform energy condition. This bounds the decoding error directly, without requiring the jammer state to be close to a thermal product state.
\section{Model and notation}\label{sec:preliminaries}

\subsection{Bosonic systems and jammer families}\label{sec:jammer-families}

A single bosonic mode is described by the Fock space $\mathcal{H} = \mathrm{span}\{\ket{n}\}_{n=0}^{\infty} \cong \ell^2(\mathbb{N}_0)$, spanned by the photon-number (Fock) states $\ket{n}$. The set of density operators on a Hilbert space $\mathcal H$ is denoted $\mathcal{P}(\mathcal{H})$, and $\hat{N} = a^{\dagger}a$ is the photon-number operator, where $a, a^\dagger$ are the annihilation and creation operators. For $t\geq 0$, let
\begin{align}
    S_t:=\frac{1}{1+t}\sum_{m=0}^{\infty}
    \left(\frac{t}{1+t}\right)^m\ketbra{m}{m}.
    \label{eq:thermal-state}
\end{align}
This is the centered single-mode thermal state with $\Tr[\hat N S_t]=t$.

On $k$ modes, let $\hat N^k:=\sum_{i=1}^k\hat N_i$, and denote by $\Pi_n^k$ its spectral projector onto total photon number $n\in\mathbb N_0$.

For $l\geq 0$, we also write
\begin{align}
    \Pi_{>l}^k:=\sum_{\substack{n\in\mathbb{N}_0\\n>l}}\Pi_n^k.
    \label{eq:high-energy-projector}
\end{align}

Fix $0\leq E<\infty$. Let $\mathcal J=(\mathcal J_k)_{k\geq1}$ be a family of nonempty jammer sets $\mathcal J_k\subseteq\mathcal P(\mathcal H_E^{\otimes k})$. We say that $\mathcal J$ satisfies a uniform energy bound in probability at $E$ if, for every $\delta>0$,

\begin{align}
    \tau_k(\delta):=\sup_{\omega\in\mathcal{J}_k}\Tr\left[\Pi_{>k(E+\delta)}^k\omega\right]\longrightarrow0.
    \label{eq:uniform-energy-in-probability}
\end{align}

Therefore the probability that the total photon number exceeds $k(E+\delta)$ tends to zero for every fixed $\delta>0$, uniformly over all admissible jammer states. No product, Gaussian, or separability assumption is imposed. This is a bound on the tail of the total photon-number distribution, not a bound on the mean energy.

\subsection{Channel}\label{sec:channel}

Each channel use couples one sender mode $A$ to one jammer mode $E$ by the same fixed two-mode passive unitary $V$, that is, a Gaussian unitary with $[V,\hat N_A+\hat N_E]=0$. The single-mode channel is
\begin{align}
    \mathcal N_\omega (\rho) = \Tr_E \left[V \left( \rho \otimes \omega \right) V^{\dagger}\right],
\end{align}
and for any $k$-mode jammer state $\omega^k\in\mathcal{P}(\mathcal{H}_E^{\otimes k})$ we define
\begin{align}
    \mathcal N_{\omega^k}^k (\rho^k) = \Tr_E \left[V^{\otimes k} \left( \rho^k \otimes \omega^k \right) \left(V^{\otimes k}\right)^{\dagger}\right].
\end{align}

Let $\lambda:=\left|M_{11}\right|^2\in(0,1)$, where $M$ is the mixing matrix of $V$ and $M_{11}$ is the coefficient of the sender mode in the receiver output, $b=M_{11}a_A+M_{12}a_E$. Since $S_t$ is phase invariant, $\mathcal N_{S_t}$ is the thermal-loss channel with transmissivity $\lambda$ and environment energy $t$, up to a fixed output phase rotation that can be included in the decoder.

\subsection{Codes and capacity}\label{sec:codes}

A blocklength-$k$ code $\mathcal{C}_k=\left(\{\rho_{k,m}\}_{m=1}^{M_k},\{D_{k,m}\}_{m=1}^{M_k}\right)$ consists of input states $\rho_{k,m}\in\mathcal{P}(\mathcal{H}_A^{\otimes k})$ and a decoding POVM $\{D_{k,m}\}_{m=1}^{M_k}$ on $\mathcal{H}_B^{\otimes k}$. Against a jammer state $\omega$, its average decoding error is
\begin{align}
    e_k(\mathcal{C}_k,\omega):=1-\frac{1}{M_k}\sum_{m=1}^{M_k}\Tr\left[D_{k,m}\mathcal{N}_{\omega}^{k}\left(\rho_{k,m}\right)\right].
    \label{eq:average-decoding-error}
\end{align}
When the code is fixed, we abbreviate this as $e_k(\omega)$.

Fix $0<N_S<\infty$. A CR-assisted code is a family $\{\mathcal C_k^\gamma\}_\gamma$ with a common message set of size $M_k$, where $\gamma$ denotes the realized common randomness, unknown to the jammer. The jammer knows the code ensemble but chooses its state independently of the transmitted message and the realized CR. We impose the mean photon-number condition
\begin{align}
    \Tr\left[\hat N^k\rho_{k,m}^\gamma\right] \leq kN_S,
    \label{eq:capacity-sender-constraint}
\end{align}
for every message $m$ and every $\gamma$.

For a jammer family $\mathcal J$, define $C^{\mathrm{CR}}(\lambda,N_S,\mathcal J)$ as the supremum of rates $R\geq0$ for which there are codes such that
\begin{align}
    \liminf_{k\to\infty}\frac{1}{k}\log_2M_k\geq R,\qquad \sup_{\omega\in\mathcal J_k}\mathbb E_\gamma\left[e_k\left(\mathcal C_k^\gamma,\omega\right)\right]\longrightarrow0.
    \label{eq:cr-capacity-operational}
\end{align}

\begin{remark}[Energy constraints]
The energy conditions we impose on the sender and the jammer are different. However, the codes we use in the achievability proof also satisfy the uniform energy bound in probability \eqref{eq:uniform-energy-in-probability} at $N_S$, for all messages and realizations of the shared randomness. Indeed, the codewords constructed in Section~\ref{sec:uniform-thermal-coding} are products of coherent states and therefore part of the family considered in Section~\ref{sec:displaced-example} at $T=0$.
\end{remark}
\section{Main result: capacity conservation}\label{sec:capacity}

Define the Gordon function by $g(x):=(x+1)\log_2(x+1)-x\log_2x$ for $x>0$ and $g(0):=0$, and set
\begin{align}
    C^{\mathrm{th}}(L):=g\left(\lambda N_S+(1-\lambda)L\right)-g\left((1-\lambda)L\right),\qquad L\geq0.
    \label{eq:thermal-capacity}
\end{align}

\begin{theorem}[Capacity conservation under an energy bound in probability]\label{thm:cr-capacity}
Fix $0<\lambda<1$, $0<N_S<\infty$, and $0\leq E<\infty$. Let $\mathcal J$ satisfy the uniform energy condition \eqref{eq:uniform-energy-in-probability}. Under the sender constraint \eqref{eq:capacity-sender-constraint}, every rate $0\leq R<C^{\mathrm{th}}(E)$ is achievable with uniformly vanishing average error over $\mathcal J_k$ using $O(\log k)$ shared random bits per block. In particular,
\begin{align}
    C^{\mathrm{CR}}(\lambda,N_S,\mathcal J)\geq C^{\mathrm{th}}(E).
    \label{eq:capacity-lower-bound}
\end{align}
If, in addition, $S_E^{\otimes k}\in\mathcal J_k$ for every $k$, then
\begin{align}
    C^{\mathrm{CR}}(\lambda,N_S,\mathcal J)=g\left(\lambda N_S+(1-\lambda)E\right)-g\left((1-\lambda)E\right).
    \label{eq:cr-capacity}
\end{align}
\end{theorem}

\section{Proof of the main theorem}\label{sec:proof-ingredients}

We now establish the individual pieces used in the proof, which are put together in Section~\ref{sec:main-proof}. Section~\ref{sec:passive-reduction} bounds the error of the randomized code against any jammer state by a polynomial factor times the worst-case error against thermal product states, plus the probability that the total photon number exceeds a cutoff. Section~\ref{sec:finite-cr} replaces Haar randomization by a finite list of passive transformations and proves rate transfer with logarithmic CR. In Section~\ref{sec:uniform-thermal-coding} we construct the uniform thermal codes needed to complete the proof.

\subsection{Passive-optical reduction}\label{sec:passive-reduction}

\subsubsection*{Passive covariance}

Let $\mathrm{U}(k)$ denote the unitary group of degree $k$. On a $k$-mode system a matrix $U\in\mathrm{U}(k)$ acts as a passive linear-optical transformation. Writing $U_X$ for the passive unitary with mixing matrix $U$ on the $k$ modes of a system $X$, the action on the annihilation operators is
\begin{align}
    U_X^{\dagger}a_{X,i}U_X=\sum_{j}U_{ij}a_{X,j}.
\end{align}
For a given unitary, we denote by $U_A$ and $U_E$ this action on the sender and jammer modes, and by $U_B$ the action on the receiver output modes. The per-use interaction $V$ is itself passive, with a $2\times2$ mixing matrix $M\in\mathrm{U}(2)$ coupling each sender mode to its own jammer mode.

Composing passive unitaries multiplies their mixing matrices \cite{weedbrook2012}. Index the modes by channel use and by input port ($A$ or $E$). The mixing matrices of $V^{\otimes k}$ and $U_A\otimes U_E$ are then $I_k\otimes M$ and $U\otimes I_2$, respectively, so the two transformations commute. Inserting $U_EU_E^{\dagger}$ at the jammer input and using invariance of the partial trace under unitaries on the discarded output gives us the joint passive covariance
\begin{align}
    U_B^{\dagger}\,\mathcal N^{k}_{\omega^k}\!\left(U_A\rho^kU_A^{\dagger}\right)U_B
    =\mathcal N^{k}_{U_E^{\dagger}\omega^kU_E}\!\left(\rho^k\right).
    \label{eq:joint-passive-covariance}
\end{align}

\subsubsection*{Passive randomization}

The sender and receiver share CR unknown to the jammer and use it to sample $U$ from normalized Haar measure on $\mathrm{U}(k)$. For each $U$, let $\mathcal C_{k,U}$ be the code obtained by applying $U_A$ after the encoder and $U_B^{\dagger}$ before the decoder. Substituting \eqref{eq:joint-passive-covariance} into the decoding error \eqref{eq:average-decoding-error} gives
\begin{align}
    e_k\left(\mathcal C_{k,U},\omega\right)=e_k\left(\mathcal C_k,U_E^{\dagger}\omega U_E\right).
    \label{eq:transformed-code-error}
\end{align}
Define the passive twirl by
\begin{align}
    \mathcal{T}_k(\omega):=
    \int_{\mathrm{U}(k)} U_E^{\dagger}\omega U_E\,dU.
    \label{eq:passive-twirl}
\end{align}
Averaging \eqref{eq:transformed-code-error} over $U$ gives the error of the resulting CR-assisted code $\mathcal{C}_k^{\mathrm{CR}}$,
\begin{align}
    e_k^{\mathrm{CR}}(\omega):=
    \int_{\mathrm{U}(k)}e_k\left( U_E^{\dagger}\omega U_E\right)\,dU
    =e_k\left(\mathcal{T}_k(\omega)\right).
    \label{eq:randomized-error-twirl}
\end{align}
The last equality uses the affine dependence of the decoding error on the jammer state.

\subsubsection*{Photon-number decomposition}

The passive twirl is particularly simple on subspaces of fixed total photon number. For $m^k=(m_1,\ldots,m_k)\in\mathbb{N}_0^k$, write $\ket{m^k}:=\ket{m_1}\otimes\cdots\otimes\ket{m_k}$. For $n\in\mathbb{N}_0$, define the set of vectors with total photon number $n$ by $\mathcal{I}_n^k:=\left\{m^k\in\mathbb{N}_0^k\mid\sum_{i=1}^km_i=n\right\}$. The spectral projector introduced in Section~\ref{sec:jammer-families}, its rank, and the maximally mixed state on its range are
\begin{align}
    \Pi_n^k = \sum_{m^k\in\mathcal{I}_n^k}\ketbra{m^k}{m^k},\qquad d_n^k:=\Tr[\Pi_n^k]=\binom{n+k-1}{n},\qquad \pi_n^k:=\frac{\Pi_n^k}{d_n^k}.
    \label{eq:number-sector-state}
\end{align}

\begin{lemma}[Passive-twirl decomposition]\label{thm:twirl-decomposition}
For every $k$-mode state $\omega$,
\begin{align}
    \mathcal{T}_k(\omega)=\sum_{n=0}^{\infty}p_n\pi_n^k,\qquad p_n:=\Tr[\Pi_n^k\omega].
    \label{eq:twirl-decomposition}
\end{align}
The thermal product state can also be expressed in terms of $\pi_n^k$:
\begin{align}
    S_t^{\otimes k}
    =\sum_{n=0}^{\infty}q_n^k(t)\pi_n^k, \qquad q_n^k(t):=
    \begin{cases}
        \delta_{n,0}, & t=0,\\
        \displaystyle\binom{n+k-1}{n}\frac{t^n}{(1+t)^{n+k}}, & t>0.
    \end{cases}
    \label{eq:thermal-sector-decomposition}
\end{align}
\end{lemma}

\begin{proof}
By Haar invariance, $V_E^{\dagger}\mathcal{T}_k(\omega)V_E=\mathcal{T}_k(\omega)$ for every $V\in\mathrm{U}(k)$. By the characterization of states invariant under passive unitaries in \cite{leverrier2009}, we therefore have $\mathcal{T}_k(\omega)=\sum_{n=0}^{\infty}r_n\pi_n^k$ for some probability distribution $(r_n)_{n\geq0}$. Since every passive unitary commutes with $\Pi_n^k$, the weights satisfy
\begin{align}
    r_n=\Tr[\Pi_n^k\mathcal{T}_k(\omega)]=\int_{\mathrm{U}(k)}\Tr[\Pi_n^kU_E^{\dagger}\omega U_E]\,dU=\Tr[\Pi_n^k\omega]=p_n.
\end{align}
Therefore $\mathcal{T}_k(\omega)=\sum_{n=0}^{\infty}p_n\pi_n^k$. Grouping the diagonal terms of $S_t^{\otimes k}$ by total photon number gives \eqref{eq:thermal-sector-decomposition}. For $t=0$, only the term with $n=0$ contributes.
\end{proof}

\begin{lemma}[Thermal upper bound at fixed total photon number]\label{thm:thermal-domination}
For every $k\geq1$ and $n\in\mathbb{N}_0$,
\begin{align}
    \pi_n^k\leq\frac{1}{q_n^k\!\left(\frac{n}{k}\right)}S_{\frac{n}{k}}^{\otimes k}.
    \label{eq:sector-domination}
\end{align}
Moreover, for every $0\leq L<\infty$ there is a constant $C_L<\infty$, independent of $n$ and $k$, such that
\begin{align}
    \frac{1}{q_n^k\!\left(\frac{n}{k}\right)}\leq C_L\sqrt{k},\qquad 0\leq n\leq\lfloor kL\rfloor,\qquad k\geq1.
    \label{eq:uniform-sector-overhead}
\end{align}
\end{lemma}
\begin{proof}
Keeping only the $n$-th positive term in \eqref{eq:thermal-sector-decomposition} with $t=\frac{n}{k}$ gives $S_{\frac{n}{k}}^{\otimes k}\geq q_n^k\!\left(\frac{n}{k}\right)\pi_n^k$, proving \eqref{eq:sector-domination}.
For $n\geq1$, the factorial expression for the binomial coefficient and Stirling's formula give
\begin{align}
    \frac{1}{q_n^k\!\left(\frac{n}{k}\right)}&=\frac{n+k}{k}\frac{n!k!}{(n+k)!}\frac{(n+k)^{n+k}}{n^nk^k}\\
    &\leq C\sqrt{\frac{n(n+k)}{k}}
\end{align}
for a universal constant $C>0$. If $n\leq kL$, this is at most $C\sqrt{L(L+1)}\sqrt{k}$. For $n=0$, we have $q_0^k(0)=1$. Therefore \eqref{eq:uniform-sector-overhead} holds with $C_L:=\max\{1,C\sqrt{L(L+1)}\}$.
\end{proof}

\subsubsection*{Reduction to the thermal family}

For a blocklength-$k$ code $\mathcal{C}_k$, define its worst-case error over the thermal family with mean photon number at most $L$ per mode by
\begin{align}
    \varepsilon_k^{\mathrm{th}}(L):=\sup_{0\leq t\leq L}e_k\left(S_t^{\otimes k}\right),\qquad L\geq0.
    \label{eq:thermal-compound-error}
\end{align}

\begin{proposition}[Passive-optical reduction]\label{thm:passive-reduction}
Fix $0\leq L<\infty$. For every $k\geq1$ and every blocklength-$k$ code $\mathcal{C}_k$, let $\mathcal{C}_k^{\mathrm{CR}}$ be the code obtained by the passive randomization above. Every jammer state $\omega^k\in\mathcal P(\mathcal H_E^{\otimes k})$ satisfies
\begin{align}
    e_k^{\mathrm{CR}}(\omega^k)\leq C_L\sqrt{k}\,\varepsilon_k^{\mathrm{th}}(L)+\Tr[\Pi_{>kL}^k\omega^k].
    \label{eq:passive-reduction}
\end{align}
Here $C_L$ is the constant from Lemma~\ref{thm:thermal-domination}, independent of $k$, the code, and the jammer state. The randomized code has the same message set as $\mathcal{C}_k$ and preserves any sender constraints that are invariant under passive unitaries.
\end{proposition}
\begin{proof}
Fix a jammer state $\omega^k$. By \eqref{eq:randomized-error-twirl}, Lemma~\ref{thm:twirl-decomposition}, and linearity,
\begin{align}
    e_k^{\mathrm{CR}}(\omega^k)=\sum_{n=0}^{\infty}p_ne_k(\pi_n^k),\qquad p_n:=\Tr[\Pi_n^k\omega^k].
\end{align}
For $n\leq\lfloor kL\rfloor$, the thermal decomposition \eqref{eq:thermal-sector-decomposition} and nonnegativity of the decoding error give
\begin{align}
    e_k\left(S_{\frac{n}{k}}^{\otimes k}\right)=\sum_{m=0}^{\infty}q_m^k\!\left(\frac{n}{k}\right)e_k(\pi_m^k)\geq q_n^k\!\left(\frac{n}{k}\right)e_k(\pi_n^k).
\end{align}
Since $\frac{n}{k}\leq L$, Lemma~\ref{thm:thermal-domination} therefore implies
\begin{align}
    e_k(\pi_n^k)\leq\frac{e_k\left(S_{\frac{n}{k}}^{\otimes k}\right)}{q_n^k\!\left(\frac{n}{k}\right)}\leq C_L\sqrt{k}\,\varepsilon_k^{\mathrm{th}}(L).
\end{align}
For $n>kL$, use $e_k(\pi_n^k)\leq1$. Splitting the sum at $kL$ gives
\begin{align}
    e_k^{\mathrm{CR}}(\omega^k)&\leq C_L\sqrt{k}\,\varepsilon_k^{\mathrm{th}}(L)\sum_{n=0}^{\lfloor kL\rfloor}p_n+\sum_{n>kL}p_n\\
    &\leq C_L\sqrt{k}\,\varepsilon_k^{\mathrm{th}}(L)+\Tr[\Pi_{>kL}^k\omega^k].
\end{align}
The code construction keeps the message set unchanged and applies only a passive unitary to each codeword, which preserves the stated sender constraints.
\end{proof}

\subsection{Finite common randomness}\label{sec:finite-cr}

For a fixed code $\mathcal{C}_k$, the average decoding error is represented by an operator $F_k$ on the jammer space:
\begin{align}
    e_k(\omega)=\Tr[F_k\omega],\qquad 0\leq F_k\leq I.
    \label{eq:error-effect}
\end{align}
For $L\geq0$, it is therefore sufficient to approximate the Haar average of $F_k$ on the subspace of at most $kL$ photons. Since this subspace is finite-dimensional, a finite list of unitaries is enough. Define
\begin{align}
    P_L^k:=\sum_{n=0}^{\lfloor kL\rfloor}\Pi_n^k,\qquad \Delta_L^k:=\Tr[P_L^k]=\binom{k+\lfloor kL\rfloor}{k}.
    \label{eq:finite-cr-cutoff}
\end{align}

\begin{proposition}[Finite passive randomization]\label{thm:finite-cr}
Fix $0\leq L<\infty$, a blocklength-$k$ code $\mathcal{C}_k$, and $0<\eta\leq1$. There is a list $U_1,\ldots,U_N\in\mathrm{U}(k)$ with
\begin{align}
    N=2^{r_k},\qquad r_k:=\left\lceil\log_2\left[\frac{8}{\eta^2}\ln\left(4\Delta_L^k\right)\right]\right\rceil
    \label{eq:finite-cr-seed}
\end{align}
such that choosing its index uniformly using $r_k$ shared random bits gives
\begin{align}
    e_k^{\mathrm{fin}}(\omega^k)&:=\frac{1}{N}\sum_{j=1}^N e_k\left(U_{j,E}^{\dagger}\omega^kU_{j,E}\right)\nonumber\\
    &\leq\left(\sqrt{C_L\sqrt{k}\,\varepsilon_k^{\mathrm{th}}(L)+\eta}+\sqrt{\Tr[\Pi_{>kL}^k\omega^k]}\right)^2\nonumber\\
    &\leq2C_L\sqrt{k}\,\varepsilon_k^{\mathrm{th}}(L)+2\eta+2\Tr[\Pi_{>kL}^k\omega^k].
    \label{eq:finite-cr-error}
\end{align}
The bound holds simultaneously for all states $\omega^k\in\mathcal P(\mathcal H_E^{\otimes k})$, chosen independently of the transmitted message and the realized CR. The list may depend on the fixed code, $L$, and $\eta$, and is public. The construction preserves the message set and every sender constraint invariant under passive unitaries.
\end{proposition}

\begin{proof}
Write $P:=P_L^k$ and initially sample $U_1,\ldots,U_N$ independently from Haar measure. On the range of $P$, define
\begin{align}
    Y_j:=PU_{j,E}F_kU_{j,E}^{\dagger}P,\qquad \overline{Y}:=\mathbb{E}[Y_j],\qquad X_j:=Y_j-\overline{Y}.
\end{align}
Since $0\leq Y_j,\overline{Y}\leq P$, the centered matrices satisfy $\mathbb{E}[X_j]=0$ and $X_j^2\leq P$. Applying Tropp's matrix Hoeffding inequality \cite[Theorem~1.3]{tropp2011} to both signs gives
\begin{align}
    \mathbb{P}\left\{\left\|\frac{1}{N}\sum_{j=1}^N Y_j-\overline{Y}\right\|_{\infty}>\eta\right\}\leq2\Delta_L^k e^{-\frac{N\eta^2}{8}}.
    \label{eq:finite-cr-hoeffding}
\end{align}
The choice \eqref{eq:finite-cr-seed} makes this probability at most $\frac{1}{2}$. Fix a list for which the norm is at most $\eta$, and define
\begin{align}
    G_k:=\frac{1}{N}\sum_{j=1}^N U_{j,E}F_kU_{j,E}^{\dagger},\qquad 0\leq G_k\leq I.
\end{align}
In particular, $e_k^{\mathrm{fin}}(\omega)=\Tr[G_k\omega]$. The passive-twirl decomposition and Lemma~\ref{thm:thermal-domination} imply
\begin{align}
    \overline{Y}=\sum_{n=0}^{\lfloor kL\rfloor}e_k(\pi_n^k)\Pi_n^k\leq \kappa_kP,\qquad \kappa_k:=C_L\sqrt{k}\,\varepsilon_k^{\mathrm{th}}(L).
\end{align}
Consequently, $PG_kP\leq(\kappa_k+\eta)P$.

Fix a jammer state $\omega^k$ and write $Q:=I-P$ and $\tau:=\Tr[Q\omega^k]$. The two diagonal contributions satisfy
\begin{align}
    e_P:=\Tr[G_kP\omega^kP]\leq \kappa_k+\eta,\qquad e_Q:=\Tr[G_kQ\omega^kQ]\leq\tau.
\end{align}
Cauchy--Schwarz bounds the absolute value of each off-diagonal contribution by $\sqrt{e_Pe_Q}$, giving
\begin{align}
    e_k^{\mathrm{fin}}(\omega^k)\leq e_P+e_Q+2\sqrt{e_Pe_Q}\leq\left(\sqrt{\kappa_k+\eta}+\sqrt{\tau}\right)^2.
\end{align}
Since $Q=\Pi_{>kL}^k$, this proves the first inequality in \eqref{eq:finite-cr-error}. The second follows from $2\sqrt{xy}\leq x+y$.
\end{proof}

\begin{corollary}[Rate transfer with logarithmic CR]\label{thm:general-jammer-families}
Fix $0\leq E<\infty$ and let $\mathcal J$ satisfy \eqref{eq:uniform-energy-in-probability}. Fix $\delta>0$ and a sequence of codes with sender constraints invariant under passive unitaries, $\varepsilon_k^{\mathrm{th}}(E+\delta)=o(k^{-1/2})$, and $\liminf_{k\to\infty}\frac{1}{k}\log_2M_k\geq R$. Passive randomization achieves rate $R$ with uniformly vanishing average error over $\mathcal J_k$. The same conclusion holds, for every fixed $\beta>0$, using at most
\begin{align}
    r_k\leq(1+2\beta)\log_2 k+O_{E,\delta,\beta}(1)
    \label{eq:logarithmic-cr-cost}
\end{align}
shared random bits per block. Both constructions leave the message sets and sender constraints unaffected.
\end{corollary}
\begin{proof}
Proposition~\ref{thm:passive-reduction} gives
\begin{align}
    \sup_{\omega\in\mathcal J_k}e_k^{\mathrm{CR}}(\omega)\leq C_{E+\delta}\sqrt{k}\,\varepsilon_k^{\mathrm{th}}(E+\delta)+\tau_k(\delta)\longrightarrow0.
\end{align}
For finite CR, set $L:=E+\delta$ and choose $\eta=k^{-\beta}$ in Proposition~\ref{thm:finite-cr}. Then
\begin{align}
    \sup_{\omega\in\mathcal J_k}e_k^{\mathrm{fin}}(\omega)\leq2C_L\sqrt{k}\,\varepsilon_k^{\mathrm{th}}(L)+2k^{-\beta}+2\tau_k(\delta)\longrightarrow0.
\end{align}
The cutoff dimension satisfies
\begin{align}
    \ln\Delta_L^k\leq k\left[1+\ln(1+L)\right].
\end{align}
Equation~\eqref{eq:finite-cr-seed} therefore gives \eqref{eq:logarithmic-cr-cost}.
\end{proof}

\subsection{Uniform thermal coding}\label{sec:uniform-thermal-coding}

\begin{lemma}[Uniform thermal coding]\label{thm:uniform-thermal-coding}
Fix $0<\lambda<1$, $0<N_S<\infty$, and $0\leq L<\infty$. For every $0\leq R<C^{\mathrm{th}}(L)$, there exist a constant $a>0$ and a sequence of codes satisfying $\Tr[\hat N^k\rho_{k,m}]\leq kN_S$ for every message, such that
\begin{align}
    \liminf_{k\to\infty}\frac{1}{k}\log_2 M_k\geq R,\qquad \varepsilon_k^{\mathrm{th}}(L)\leq e^{-ka}
    \label{eq:uniform-thermal-coding}
\end{align}
for all sufficiently large $k$, with $\varepsilon_k^{\mathrm{th}}$ as in \eqref{eq:thermal-compound-error}. Each blocklength has one decoder for the entire interval $0\leq t\leq L$. The codewords can be chosen as products of coherent states.
\end{lemma}
\begin{proof}
Write $W_t(x):=\mathcal N_{S_t}(\ketbra{\alpha_x}{\alpha_x})$ for the output corresponding to a coherent input. Approximating circular Gaussian modulation in the presence of a thermal environment with mean photon number $t=L$ gives an ensemble with probabilities $p(x)$ on a finite alphabet $\mathcal X$ such that $\sum_xp(x)| \alpha_x|^2 <N_S$ and $\chi(p, W_L) >R$. Increasing $t$ adds Gaussian displacement noise at the output, so data processing gives $\inf_{0\leq t\leq L}\chi(p,W_t)=\chi(p,W_L)$. To apply the finite-dimensional coding theorem, we truncate the receiver output at photon number $J$ and call the event that the output contains more than $J$ photons overflow, which is recorded in a state $\ket{^>\hspace{-0.3em}J}$:
\begin{align}
    P_J:=\sum_{m=0}^J\ketbra{m}{m},\qquad \mathcal Q_J(\sigma):=P_J\sigma P_J+\Tr[(I-P_J)\sigma]\ketbra{^>\hspace{-0.3em}J}{^>\hspace{-0.3em}J}.
    \label{eq:capacity-receiver-truncation}
\end{align}
Appendix~\ref{sec:finite-thermal-approximation} gives the finite-ensemble construction and shows that one can fix $J$ such that $\inf_{0\leq t\leq L}\chi(p,\mathcal Q_J\circ W_t)>R$.

Write $V_t:=\mathcal Q_J\circ W_t$ for the fixed truncated channels and $d:=J+2$ for their output dimension. For $\ell\in\mathbb N$, let $\mathcal X_\ell := \left\{x^\ell\in\mathcal X^\ell:\sum_{i=1}^{\ell}|\alpha_{x_i}|^2\leq\ell N_S\right\}$ be the set of input sequences satisfying the energy constraint, $\epsilon_\ell:=p^{\otimes\ell}(\mathcal X_\ell^c)$ the probability of violating it, and $q_\ell:=p^{\otimes\ell}(\,\cdot\mid \mathcal X_\ell)$ the conditioned distribution. Since the mean photon number $\sum_xp(x) |\alpha_x|^2$ is strictly below $N_S$, the law of large numbers implies $\epsilon_\ell\to0$. Let $X^\ell\sim p^{\otimes\ell}$, let $B^\ell$ be the corresponding truncated receiver output of $V_t^{\otimes\ell}$, and set $F:=\mathbf{1}_{\{X^\ell\in\mathcal X_\ell\}}$. Call $\bar q_\ell$ the distribution conditioned on $\mathcal X_\ell^c$. By the chain rule for mutual information,
\begin{align}
    \ell\chi(p,V_t) = I(F;B^\ell)+(1-\epsilon_\ell)\chi(q_\ell,V_t^{\otimes\ell})+\epsilon_\ell\chi(\bar q_\ell,V_t^{\otimes\ell} ).
\end{align}
Using $I(F;B^\ell)\leq h_2 (\epsilon_\ell)$ and $\chi(\bar q_\ell,V_t^{\otimes\ell}) \leq \ell \log_2d$, we have
\begin{align}
    \chi(q_\ell, V_t^{\otimes\ell}) \geq \ell\chi(p,V_t)-\epsilon_\ell\ell\log_2d-h_2 (\epsilon_\ell)
\end{align}
uniformly in $t$, where $h_2$ is the binary entropy.

Fix $\ell$ sufficiently large such that $\inf_{0\leq t\leq L}\chi(q_\ell,V_t^{\otimes\ell})>\ell R$. We apply the compound classical-quantum coding theorem \cite[Theorem~1 and Remark~5]{bjelakovic2012} to the channels $V_t^{\otimes\ell}$ with input alphabet $\mathcal X_\ell$, at a rate between $\ell R$ and this infimum. For some $b>0$ and all sufficiently large $n$, it gives a code for $n$ uses of $V_t^{\otimes\ell}$ with one decoder for all $0\leq t\leq L$ and average error at most $e^{-nb}$ uniformly in $t$. Every codeword is a product of coherent states with total mean photon number at most $n\ell N_S$. Since $V_t=\mathcal Q_J\circ W_t$, the receiver achieves the same error for $W_t$ by applying $\mathcal Q_J$ to each output mode before decoding. For arbitrary blocklength $k$, use the code with $n=\lfloor k/\ell\rfloor$ and vacuum in the other $k-n\ell$ modes, ignoring their outputs. This preserves the sender constraint and asymptotic rate, and gives \eqref{eq:uniform-thermal-coding} for any fixed $0<a<b/\ell$ and sufficiently large $k$.
\end{proof}

\subsection{Completion of the proof}\label{sec:main-proof}
We now combine these parts into a proof of Theorem~\ref{thm:cr-capacity}. For achievability, fix $0\leq R<C^{\mathrm{th}}(E)$. Continuity gives a fixed $\delta>0$ with $R<C^{\mathrm{th}}(E+\delta)$. Lemma~\ref{thm:uniform-thermal-coding} at $L=E+\delta$ supplies codes with asymptotic rate at least $R$ and $\varepsilon_k^{\mathrm{th}}(E+\delta)\leq e^{-ka}$ for some $a>0$ and sufficiently large $k$. Applying the construction of Corollary~\ref{thm:general-jammer-families} with $\beta=1$ gives
\begin{align}
    \sup_{\omega\in\mathcal J_k}e_k^{\mathrm{fin}}(\omega)&\leq2C_{E+\delta}\sqrt{k}\,e^{-ka}+\frac{2}{k}+2\tau_k(\delta)\longrightarrow0,\\
    r_k&\leq3\log_2 k+O_{E,\delta}(1).
\end{align}
The first error term vanishes because exponential decay dominates the polynomial overhead, the second is the vanishing finite-randomization error, and the third tends to zero by the uniform energy condition \eqref{eq:uniform-energy-in-probability}. The construction preserves the message sets and hence the rate. Since every passive unitary commutes with $\hat N^k$, it also preserves the sender constraint for every message and every CR realization. Thus rate $R$ is achievable with uniformly vanishing error over $\mathcal J_k$ and $O(\log k)$ shared random bits per block.

For the converse, suppose that $S_E^{\otimes k}\in\mathcal J_k$ for every $k$, so the jammer may choose $S_E^{\otimes k}$. For each $k$, select a shared randomness realization whose error against this fixed jammer is no larger than its CR average. Any CR-assisted code sequence with vanishing worst-case error therefore gives thermal-loss codes with the same number of messages and the sender constraint \eqref{eq:capacity-sender-constraint}. The thermal-loss classical capacity converse \cite{giovannetti2014} implies $\limsup_{k\to\infty}\frac{1}{k}\log_2M_k\leq C^{\mathrm{th}}(E)$, which proves the upper bound.

\section{Jammer families and the role of energy concentration}\label{sec:examples}

For the first three families, the uniform energy condition \eqref{eq:uniform-energy-in-probability} guarantees every rate below $C^{\mathrm{th}}(E)$. If the family also contains $S_E^{\otimes k}$ for every $k$, its capacity equals $C^{\mathrm{th}}(E)$. The final example shows how a jammer with mean total photon number $kE$ can rule out every positive rate for any $E>0$.

\subsection{Product Gaussian jammers}\label{sec:gaussian-example}

For $0\leq E<\infty$, define
\begin{align}
    \mathcal{G}(E):=
    \left\{\rho \in \mathcal P(\mathcal H) \mid \rho \text{ is Gaussian and }\Tr[\hat N\rho]\leq E\right\}.
\end{align}

\begin{lemma}[Gaussian photon-number concentration]\label{thm:gaussian-concentration}
For every $0\leq E<\infty$ and $\delta>0$, there is a constant $c_{E,\delta}>0$ such that every product state $\omega^k=\bigotimes_{i=1}^k\omega_i$ with $\omega_i\in\mathcal{G}(E)$ satisfies
\begin{align}
    \Tr\left[\Pi_{>k(E+\delta)}^k\omega^k\right]\leq e^{-kc_{E,\delta}},\qquad k\geq1.
    \label{eq:gaussian-energy-tail}
\end{align}
\end{lemma}
\begin{proof}
Choose $\eta_E>0$ with $1-e^{-\eta_E}\leq\frac{1}{4(E+1)}$. For this choice, Appendix~\ref{sec:gaussian-exponential-moment} gives the uniform bound
\begin{align}
    \sup_{\rho\in\mathcal G(E)}\Tr\left[\rho e^{\eta_E\hat N}\right]\leq 2e^{\frac{1}{2}}.
    \label{eq:gaussian-exponential-moment}
\end{align}
Fix $\rho\in\mathcal G(E)$. Set $\lambda_E:=\frac{\eta_E}{2}$ and $f_\rho(\lambda):=\ln\Tr[\rho e^{\lambda\hat N}]$. Since $x^2e^{\lambda x}$ is bounded by a constant times $e^{\eta_E x}$ uniformly over $x\geq0$ and $0\leq\lambda\leq\lambda_E$, the bound above implies
\begin{align}
    f_\rho''(\lambda)\leq\Tr\left[\rho\hat N^2e^{\lambda\hat N}\right]\leq2K_E,\qquad 0\leq\lambda\leq\lambda_E,
\end{align}
for some $0<K_E<\infty$ depending only on $E$. Since $f_\rho(0)=0$ and $f_\rho'(0)=\Tr[\hat N\rho]$, Taylor's theorem shows
\begin{align}
    \ln\Tr\left[\rho e^{\lambda\left(\hat N-\Tr[\hat N\rho]\right)}\right]\leq K_E\lambda^2,\qquad 0\leq\lambda\leq\lambda_E.
    \label{eq:uniform-centered-moment}
\end{align}
For $\omega^k=\bigotimes_{i=1}^k\omega_i$, the exponential Markov inequality, the product structure, and $\Tr[\hat N\omega_i]\leq E$ therefore give
\begin{align}
    \Tr\left[\Pi_{>k(E+\delta)}^k\omega^k\right]&\leq e^{-\lambda k(E+\delta)}\prod_{i=1}^k\Tr\left[\omega_i e^{\lambda\hat N}\right]\\
    &\leq e^{-k\left(\lambda\delta-K_E\lambda^2\right)},\qquad 0<\lambda\leq\lambda_E.
\end{align}
Define
\begin{align}
    c_{E,\delta}:=\sup_{0<\lambda\leq\lambda_E}\left\{\lambda\delta-K_E\lambda^2\right\}.
    \label{eq:gaussian-tail-exponent}
\end{align}
This constant depends only on $E$ and $\delta$ and is positive because $\lambda\delta-K_E\lambda^2>0$ for sufficiently small $\lambda>0$. Optimizing the preceding bound over $\lambda$ proves \eqref{eq:gaussian-energy-tail}.
\end{proof}

\begin{corollary}[Product Gaussian jammers]\label{thm:gaussian-application}
Let $\mathcal J_k^{\mathrm G}:=\{\bigotimes_{i=1}^k\omega_i\mid\omega_i\in\mathcal G(E)\}$. This family satisfies \eqref{eq:uniform-energy-in-probability} and contains $S_E^{\otimes k}$ at every blocklength. Consequently,
\begin{align}
    C^{\mathrm{CR}}(\lambda,N_S,\mathcal J^{\mathrm G})=C^{\mathrm{th}}(E),
\end{align}
with every rate below capacity achievable using $O(\log k)$ shared random bits. Moreover, for every $\delta>0$ and every blocklength-$k$ code, the Haar-randomized code satisfies
\begin{align}
    \sup_{\omega^k\in\mathcal J_k^{\mathrm G}}e_k^{\mathrm{CR}}(\omega^k)\leq C_{E+\delta}\sqrt{k}\,\varepsilon_k^{\mathrm{th}}(E+\delta)+e^{-kc_{E,\delta}}.
    \label{eq:gaussian-passive-reduction}
\end{align}
\end{corollary}
\begin{proof}
Lemma~\ref{thm:gaussian-concentration} verifies the energy condition, and $S_E\in\mathcal G(E)$. Theorem~\ref{thm:cr-capacity} gives the capacity statement. Substituting the Gaussian tail bound into Proposition~\ref{thm:passive-reduction} gives \eqref{eq:gaussian-passive-reduction}.
\end{proof}

\begin{remark}[Exponential accuracy]\label{thm:finite-cr-exponent}
Fix $\delta>0$ and set $L:=E+\delta$. For product Gaussian jammers, if $\varepsilon_k^{\mathrm{th}}(L)\leq e^{-ka}$ for some $a>0$ and all sufficiently large $k$, choosing $\eta=e^{-kb}$ with $b>0$ gives
\begin{align}
    r_k&\leq\frac{2b}{\ln 2}k+\log_2 k+O_{E,\delta,b}(1),\\
    e_k^{\mathrm{fin}}(\omega^k)&\leq2C_L\sqrt{k}\,e^{-ka}+2e^{-kb}+2e^{-kc_{E,\delta}}.
\end{align}
Therefore this construction achieves an error exponent of at least $\min\{a,b,c_{E,\delta}\}$. Choosing $b\geq\min\{a,c_{E,\delta}\}$ preserves the exponent guaranteed by the Haar randomization.
\end{remark}

\subsection{States with a strict photon-number cutoff}\label{sec:cutoff-example}

\begin{example}[Correlated and entangled jammer states]\label{thm:cutoff-jammers}
Using the cutoff projector from \eqref{eq:finite-cr-cutoff}, let
\begin{align}
    \mathcal J_k^{\mathrm{cut}}:=\left\{\omega\in\mathcal P(\mathcal H_E^{\otimes k})\mid\omega=P_E^k\omega P_E^k\right\}.
\end{align}
Every state in this family is supported on total photon numbers at most $\lfloor kE\rfloor$, so $\tau_k(\delta)=0$ for every $\delta>0$. The family allows arbitrary correlations and entanglement within the cutoff subspace. For Fock-product jammers $\omega=\bigotimes_{i=1}^k\ketbra{n_i}{n_i}$, the block energy bound $\sum_i n_i\leq kE$ implies membership, without any restriction on how the photons are distributed among modes.

Theorem~\ref{thm:cr-capacity} gives achievability of every rate below $C^{\mathrm{th}}(E)$ for this family. Enlarging each set to $\widetilde{\mathcal J}_k^{\mathrm{cut}}:=\mathcal J_k^{\mathrm{cut}}\cup\{S_E^{\otimes k}\}$ preserves the uniform energy condition by Lemma~\ref{thm:gaussian-concentration}, so the enlarged family has capacity $C^{\mathrm{th}}(E)$.
\end{example}

\subsection{Displaced Gaussian products}\label{sec:displaced-example}

\begin{example}[Displaced Gaussian products]\label{thm:displaced-gaussian-jammers}
Another admissible family consists of displaced products of centered Gaussian states:
\begin{align}
    \omega=\bigotimes_{i=1}^kD(\alpha_i)\sigma_iD(\alpha_i)^{\dagger},\qquad \nu_i:=\Tr[\hat N\sigma_i]\leq T,\qquad \sum_{i=1}^k\left(\nu_i+|\alpha_i|^2\right)\leq kE,
\end{align}
where $0\leq T<\infty$ is fixed and each $\sigma_i$ is Gaussian with $\Tr[a\sigma_i]=0$. The bound on $\nu_i$ includes both thermal and squeezing energy, while individual displacement energies may grow with $k$. For $\rho_i:=D(\alpha_i)\sigma_iD(\alpha_i)^\dagger$, set $c_i:=\Tr[a^2\sigma_i]$. Cauchy--Schwarz gives $|c_i|^2\leq\nu_i(\nu_i+1)$. Applying Wick's rule in the centered state $\sigma_i$ and using $D(\alpha_i)^\dagger aD(\alpha_i)=a+\alpha_i$ gives
\begin{align}
    \operatorname{Var}_{\rho_i}(\hat N)&=\nu_i(\nu_i+1)+|c_i|^2+(2\nu_i+1)|\alpha_i|^2+2\operatorname{Re}\left(\overline{\alpha_i}^{\,2}c_i\right)\nonumber\\
    &\leq 2\nu_i(\nu_i+1)+(4\nu_i+2)|\alpha_i|^2\nonumber\\
    &\leq (4T+2)\left(\nu_i+|\alpha_i|^2\right),
\end{align}
where we used $\sqrt{\nu_i(\nu_i+1)}\leq\nu_i+\frac12$ and $\nu_i\leq T$. The product structure makes the photon-number measurements independent, so
\begin{align}
    \operatorname{Var}_{\omega}(\hat N^k)\leq(4T+2)\sum_{i=1}^k\left(\nu_i+|\alpha_i|^2\right)\leq(4T+2)kE.
\end{align}
Chebyshev's inequality therefore gives $\tau_k(\delta)\leq\frac{(4T+2)E}{k\delta^2}\longrightarrow0$. Theorem~\ref{thm:cr-capacity} gives achievability of every rate below $C^{\mathrm{th}}(E)$. If $T\geq E$, this family also contains $S_E^{\otimes k}$, giving capacity equality.
\end{example}

\subsection{A concentrated thermal jammer}\label{sec:concentrated-thermal}

The uniform energy condition \eqref{eq:uniform-energy-in-probability} cannot be replaced by a bound on the mean energy alone. Fix $E>0$. The displaced Gaussian family in Section~\ref{sec:displaced-example} allows a coherent state of mean photon number $kE$ in one mode and vacuum in the others. Its total photon number is Poisson with mean $kE$, so the block average converges in probability to $E$. The concentrated thermal jammer with the same mean energy is
\begin{align}
    \omega_k^{\mathrm{conc}}:=S_{kE}\otimes S_0^{\otimes(k-1)}.
\end{align}
The total photon number is geometric with mean $kE$. By \eqref{eq:thermal-state}, for every $\delta>0$ its upper tail satisfies
\begin{align}
    \Tr\left[\Pi_{>k(E+\delta)}^k\omega_k^{\mathrm{conc}}\right]=\left(\frac{kE}{1+kE}\right)^{\lfloor k(E+\delta)\rfloor+1}\longrightarrow e^{-\frac{E+\delta}{E}}.
    \label{eq:concentrated-thermal-tail}
\end{align}
If the occupied mode is known, the sender can leave it unused and communicate over the other $k-1$ modes. We allow the jammer to choose any passive rotation of this state. Its possible states form the Gaussian family
\begin{align}
    \mathcal J_k^{\mathrm{orb}}:=\left\{U_E^\dagger\omega_k^{\mathrm{conc}}U_E\mid U\in\mathrm U(k)\right\}.
\end{align}
Since passive transformations preserve $\hat N^k$, every member has the same total photon-number distribution.

\begin{proposition}[Zero capacity under concentrated thermal jamming]\label{thm:concentrated-thermal}
Fix $0<\lambda<1$, $0<N_S<\infty$, and $E>0$. Under the sender constraint \eqref{eq:capacity-sender-constraint}, $C^{\mathrm{CR}}(\lambda,N_S,\mathcal J^{\mathrm{orb}})=0$ even with unlimited shared randomness. More precisely, for any sequence of CR-assisted codes $\{\mathcal C_k^\gamma\}_\gamma$ with $\liminf_{k\to\infty}\frac{1}{k}\log_2 M_k\geq R>0$, the worst-case average error
\begin{align}
    \varepsilon_k^{\mathrm{orb}}:=\sup_{\omega\in\mathcal J_k^{\mathrm{orb}}}\mathbb E_\gamma\left[e_k\left(\mathcal C_k^\gamma,\omega\right)\right]
\end{align}
satisfies
\begin{align}
    \liminf_{k\to\infty}\varepsilon_k^{\mathrm{orb}}\geq e^{-\frac{L}{E}}\left(1-\frac{C^{\mathrm{th}}(L)}{R}\right)
    \label{eq:concentrated-thermal-error}
\end{align}
for every $L>0$.
\end{proposition}
\begin{proof}
Write $\bar e_k(\omega):=\mathbb E_\gamma[e_k(\mathcal C_k^\gamma,\omega)]$. The worst-case error is at least the Haar average over the jammer's choice of mode. By affinity in the jammer state, this gives $\varepsilon_k^{\mathrm{orb}}\geq\bar e_k(\mathcal T_k(\omega_k^{\mathrm{conc}}))$ for every CR-assisted code.

For $k\geq2$, let $T_k$ be a random variable on $[0,kE]$ with $\frac{T_k}{kE}\sim\mathrm{Beta}(1,k-1)$. The same random energy parameter $T_k$ applies to all $k$ modes in the mixture
\begin{align}
    \mathcal T_k(\omega_k^{\mathrm{conc}})=\mathbb E\left[S_{T_k}^{\otimes k}\right].
    \label{eq:concentrated-thermal-twirl}
\end{align}
By Lemma~\ref{thm:twirl-decomposition}, it suffices to compare the coefficients of $\pi_n^k$ in both decompositions. In the average of the thermal weight $q_n^k(kEb)$ from \eqref{eq:thermal-sector-decomposition} over the beta-distributed variable $b=\frac{T_k}{kE}$, substitute $u=\frac{(1+kE)b}{1+kEb}$. This gives
\begin{align}
    \mathbb E\left[q_n^k(T_k)\right]=\frac{(kE)^n}{(1+kE)^{n+1}}(k-1)\binom{n+k-1}{n}\int_0^1 u^n(1-u)^{k-2}\,du=\frac{(kE)^n}{(1+kE)^{n+1}},
\end{align}
which is precisely the probability of observing a total of $n$ photons in $\omega_k^{\mathrm{conc}}$.

Set $R_k:=\frac{1}{k}\log_2 M_k$. For jammer state $S_t^{\otimes k}$, the sender constraint limits the mean total photon number of the message-averaged output to $k(\lambda N_S+(1-\lambda)t)$ for each realization of the shared randomness. Therefore its entropy is at most $k g(\lambda N_S+(1-\lambda)t)$, the entropy of the thermal product state with the same mean photon number. The minimum output entropy of $\mathcal N_{S_t}^{\otimes k}$ is $k g((1-\lambda)t)$~\cite{giovannetti2014}. Thus the Holevo information is at most $kC^{\mathrm{th}}(t)$, and Fano's inequality followed by averaging over the shared randomness gives
\begin{align}
    \left(1-\bar e_k(S_t^{\otimes k})\right)kR_k\leq kC^{\mathrm{th}}(t)+1.
\end{align}
Fix $L>0$. Since $g$ is concave, $C^{\mathrm{th}}(t)$ is nonincreasing in $t$, so restricting to the event $T_k\geq L$ in \eqref{eq:concentrated-thermal-twirl} gives, for all sufficiently large $k$,
\begin{align}
    \varepsilon_k^{\mathrm{orb}}\geq\Pr(T_k\geq L)\left(1-\frac{C^{\mathrm{th}}(L)}{R_k}-\frac{1}{kR_k}\right).
\end{align}
The beta tail is $\Pr(T_k\geq L)=\left(1-\frac{L}{kE}\right)^{k-1}\to e^{-\frac{L}{E}}$. Taking the lower limit proves \eqref{eq:concentrated-thermal-error}. Since $C^{\mathrm{th}}(L)\to0$ as $L\to\infty$, the bound is strictly positive for sufficiently large $L$, and therefore no rate $R>0$ is achievable.
\end{proof}

The family of all jammer states satisfying $\Tr[\hat N^k\omega]\leq kE$ contains $\mathcal J_k^{\mathrm{orb}}$ at every blocklength. Its CR-assisted capacity is therefore zero for every $E>0$.

\section{Conclusion}
We have shown that every rate below the thermal-loss capacity is achievable against bosonic jammer families satisfying a uniform energy bound in probability, even when the jammer prepares non-Gaussian states with arbitrary correlations or entanglement across channel uses. If the family contains the corresponding thermal product states, its CR-assisted capacity equals the thermal-loss capacity. The key observation is that, after the passive twirl, any jammer states with the same total photon-number distribution produce the same decoding error. This allows us to reduce the analysis of general quantum jamming attacks to that of a one-parameter family of thermal product states.

The randomization employed in our proof has a direct optical interpretation. The sender and receiver can agree publicly on a list of passive linear-optical transformations and use $O(\log k)$ shared random bits to select one for each block of $k$ channel uses. Since the codewords can be chosen as products of coherent states, the sender can implement the selected transformation by adjusting the modulation amplitudes without changing the total mean photon number of each codeword. The receiver undoes the mixing before decoding.

Reliable transmission in the presence of active interference is a basic requirement of secure optical communication. Our results give the thermal-loss capacity an operational meaning even in situations where little is known about the physical nature of the interference. Under the uniform energy condition, a single coding scheme can be used to achieve reliable transmission for the whole family of admissible attacks, without having to identify the jammer's state or estimate its correlations. At the same time, the fact that reliable communication at a positive rate is not possible under a mean energy constraint alone highlights the need to account for photon-number fluctuations when assessing the resilience of optical communication systems to quantum jamming.
\begin{acknowledgements}
This work was financed by the Federal Ministry of Research, Technology and Space (BMFTR) of Germany in the Q-TREX project, grant number 16KISR026, as well as the QD-CamNetz project, grant number 16KISQ077. Further financial support was received from the Deutsche Forschungsgemeinschaft (DFG) via grant NO~1129/2-1. Finally, this work was supported by the Bavarian Ministry of Economic Affairs, Regional Development and Energy as part of the project ``6G und Quantentechnologie'' (6GQT).
\end{acknowledgements}
\section*{Author contributions and AI usage}

Janis Nötzel proposed the research topic, supervised the project, and drafted the majority of the Introduction. Florian Seitz conducted the research, developed the mathematical results and proofs, and drafted the remaining sections of the manuscript. Both authors contributed to revising the manuscript.

Codex with GPT-6 Astra and GPT-6.3 Astra was used in drafting and revising text based on author-provided outlines, as well as grammar and spelling corrections. It was also used to support literature research, identify and adapt relevant mathematical techniques and prior results, examine mathematical arguments, and write code for numerical checks. All AI-assisted material was reviewed by the authors, who verified the mathematical results and take full responsibility for the final manuscript.

\newpage
\bibliographystyle{quantum}
\bibliography{references}

@incollection{bjelakovic2012,
author="Bjelakovi{\'{c}}, Igor
and Boche, Holger
and Jan{\ss}en, Gisbert
and N{\"o}tzel, Janis",
editor="Aydinian, Harout
and Cicalese, Ferdinando
and Deppe, Christian",
title="Arbitrarily Varying and Compound Classical-Quantum Channels and a Note on Quantum Zero-Error Capacities",
bookTitle="Information Theory, Combinatorics, and Search Theory: In Memory of Rudolf Ahlswede",
year="2013",
publisher="Springer Berlin Heidelberg",
address="Berlin, Heidelberg",
pages="247--283",
isbn="978-3-642-36899-8",
doi="10.1007/978-3-642-36899-8_11",
url="https://doi.org/10.1007/978-3-642-36899-8_11"
}

@article{winter2016,
    author  = {Winter, Andreas},
    title   = {Tight Uniform Continuity Bounds for Quantum Entropies: Conditional Entropy, Relative Entropy Distance and Energy Constraints},
    journal = {Communications in Mathematical Physics},
    year    = {2016},
    volume  = {347},
    number  = {1},
    pages   = {291--313},
    doi     = {10.1007/s00220-016-2609-8},
    url     = {https://doi.org/10.1007/s00220-016-2609-8}
}

@article{giovannetti2014,
  author  = {Giovannetti, V. and García-Patrón, R. and Cerf, N. J. and Holevo, A. S.},
  title   = {Ultimate classical communication rates of quantum optical channels},
  journal = {Nature Photonics},
  year    = {2014},
  volume  = {8},
  number  = {10},
  pages   = {796--800},
  doi     = {10.1038/nphoton.2014.216},
  url     = {https://doi.org/10.1038/nphoton.2014.216}
}

@article{leverrier2009,
   title={Quantum de {Finetti} theorem in phase-space representation},
   volume={80},
   ISSN={1094-1622},
   url={http://dx.doi.org/10.1103/PhysRevA.80.010102},
   DOI={10.1103/physreva.80.010102},
   number={1},
   journal={Physical Review A},
   pages = {010102(R)},
   publisher={American Physical Society (APS)},
   author={Leverrier, Anthony and Cerf, Nicolas J.},
   year={2009}}

@article{leverrier2018,
    author = {Leverrier, Anthony},
    title = {{$\mathrm{SU}(p,q)$} coherent states and a {Gaussian} de {Finetti} theorem},
    journal = {Journal of Mathematical Physics},
    volume = {59},
    number = {4},
    pages = {042202},
    year = {2018},
    month = {04},
    issn = {0022-2488},
    doi = {10.1063/1.5007334},
    url = {https://doi.org/10.1063/1.5007334},
    eprint = {1612.05080},
}

@article{leverrier2017,
  title = {Security of Continuous-Variable Quantum Key Distribution via a {Gaussian} de {Finetti} Reduction},
  author = {Leverrier, Anthony},
  journal = {Physical Review Letters},
  volume = {118},
  issue = {20},
  pages = {200501},
  numpages = {5},
  year = {2017},
  month = {May},
  publisher = {American Physical Society},
  doi = {10.1103/PhysRevLett.118.200501},
  url = {https://link.aps.org/doi/10.1103/PhysRevLett.118.200501}
}

@article{weedbrook2012,
   title={Gaussian quantum information},
   volume={84},
   ISSN={1539-0756},
   url={http://dx.doi.org/10.1103/RevModPhys.84.621},
   DOI={10.1103/revmodphys.84.621},
   number={2},
   journal={Reviews of Modern Physics},
   publisher={American Physical Society (APS)},
   author={Weedbrook, Christian and Pirandola, Stefano and García-Patrón, Raúl and Cerf, Nicolas J. and Ralph, Timothy C. and Shapiro, Jeffrey H. and Lloyd, Seth},
   year={2012},
   month=May, pages={621--669} }

@article{tropp2011,
  author  = {Tropp, Joel A.},
  title   = {User-Friendly Tail Bounds for Sums of Random Matrices},
  journal = {Foundations of Computational Mathematics},
  year    = {2012},
  volume  = {12},
  number  = {4},
  pages   = {389--434},
  doi     = {10.1007/s10208-011-9099-z},
  url     = {https://doi.org/10.1007/s10208-011-9099-z}
}

@INPROCEEDINGS{seitz2025,
  author={Seitz, Florian and Nötzel, Janis},
  booktitle={GLOBECOM 2025 - 2025 IEEE Global Communications Conference}, 
  title={Detecting Symmetrizability in Physical Systems}, 
  year={2025},
  volume={},
  number={},
  pages={4687--4692},
  publisher={IEEE},
  doi={10.1109/GLOBECOM59602.2025.11431861}}

@INPROCEEDINGS{noetzel2025,
  author={Nötzel, Janis and Seitz, Florian},
  booktitle={2025 IEEE Information Theory Workshop (ITW)}, 
  title={Data Transmission over a Bosonic Arbitrarily Varying Quantum Channel}, 
  year={2025},
  volume={},
  number={},
  pages={1--6},
  publisher={IEEE},
  doi={10.1109/ITW62417.2025.11240401}}

@misc{noetzel2026,
    author = {N{\"o}tzel, Janis and Seitz, Florian},
    title = {Transmitting Correlation for Data Transmission over the Bosonic Arbitrarily Varying Channel},
    year = {2026},
    eprint={2603.02078},
    archivePrefix={arXiv},
    primaryClass={quant-ph},
    doi = {10.48550/arXiv.2603.02078}
}

@article{ahlswede1978,
    author = {Ahlswede, Rudolf},
    title = {Elimination of correlation in random codes for arbitrarily varying channels},
    journal = {Zeitschrift f{\"u}r Wahrscheinlichkeitstheorie und Verwandte Gebiete},
    volume = {44},
    number = {2},
    pages = {159--175},
    year = {1978},
    doi = {10.1007/BF00533053},
    url = {https://doi.org/10.1007/BF00533053}
}

@article{karumanchi2016,
  author={Karumanchi, Siddharth and Mancini, Stefano and Winter, Andreas and Yang, Dong},
  title={Quantum Channel Capacities With Passive Environment Assistance},
  journal={IEEE Transactions on Information Theory},
  year={2016},
  volume={62},
  number={4},
  pages={1733--1747},
  doi={10.1109/TIT.2016.2522192}
}

@INPROCEEDINGS{boche2018,
  author={Boche, Holger and Deppe, Christian and Nötzel, Janis and Winter, Andreas},
  booktitle={2018 IEEE International Symposium on Information Theory (ISIT)}, 
  title={Fully Quantum Arbitrarily Varying Channels: Random Coding Capacity and Capacity Dichotomy}, 
  year={2018},
  volume={},
  number={},
  pages={2012--2016},
  publisher={IEEE},
  doi={10.1109/ISIT.2018.8437610}}

@article{christandl2009,
  title = {Postselection Technique for Quantum Channels with Applications to Quantum Cryptography},
  author = {Christandl, Matthias and K{\"o}nig, Robert and Renner, Renato},
  journal = {Physical Review Letters},
  volume = {102},
  issue = {2},
  pages = {020504},
  numpages = {4},
  year = {2009},
  month = {Jan},
  publisher = {American Physical Society},
  doi = {10.1103/PhysRevLett.102.020504},
  url = {https://link.aps.org/doi/10.1103/PhysRevLett.102.020504}
}

@article{hughes1987,
  author  = {Hughes, Brian and Narayan, Prakash},
  title   = {Gaussian Arbitrarily Varying Channels},
  journal = {IEEE Transactions on Information Theory},
  year    = {1987},
  volume  = {33},
  number  = {2},
  pages   = {267--284},
  doi     = {10.1109/TIT.1987.1057288}
}

@article{bbt1959,
 ISSN = {00034851, 21688990},
 URL = {http://www.jstor.org/stable/2237466},
 author = {David Blackwell and Leo Breiman and A. J. Thomasian},
 journal = {The Annals of Mathematical Statistics},
 number = {4},
 pages = {1229--1241},
 publisher = {Institute of Mathematical Statistics},
 title = {The Capacity of a Class of Channels},
 urldate = {2026-12-13},
 volume = {30},
 year = {1959},
 doi = {10.1214/aoms/1177706106}
}

@article{bbnQuantumCompound,
  author = {Bjelakovi{\'c}, Igor and Boche, Holger and N{\"o}tzel, Janis},
  title = {Entanglement Transmission and Generation under Channel Uncertainty: Universal Quantum Channel Coding},
  journal = {Communications in Mathematical Physics},
  volume = {292}, number = {1}, pages = {55--97}, year = {2009},
  doi = {10.1007/s00220-009-0887-0}
}

@ARTICLE{csiszar-narayan,
  author={Csisz{\'a}r, Imre and Narayan, Prakash},
  journal={IEEE Transactions on Information Theory}, 
  title={Capacity of the {G}aussian arbitrarily varying channel}, 
  year={1991},
  volume={37},
  number={1},
  pages={18-26},
  doi={10.1109/18.61125}}

@article{lancienWinter,
  author    = {Lancien, C{\'e}cilia and Winter, Andreas},
  title     = {Flexible constrained de {F}inetti reductions and applications},
  journal   = {Journal of Mathematical Physics},
  volume    = {58},
  number    = {9},
  pages     = {092203},
  year      = {2017},
  month     = sep,
  publisher = {AIP Publishing},
  doi       = {10.1063/1.5003633},
}

@article{shannon1948mathematical,
  author  = {Shannon, Claude E.},
  title   = {A Mathematical Theory of Communication},
  journal = {The Bell System Technical Journal},
  year    = {1948},
  volume  = {27},
  pages   = {379--423, 623--656},
  doi     = {10.1002/j.1538-7305.1948.tb01338.x}
}

@article{wolfowitz1959simultaneous,
  author  = {Wolfowitz, Jacob},
  title   = {Simultaneous Channels},
  journal = {Archive for Rational Mechanics and Analysis},
  year    = {1959},
  volume  = {4},
  number  = {1},
  pages   = {371--386},
  doi     = {10.1007/BF00281397}
}

@article{ahlswedeBlinovsky,
  author  = {Ahlswede, Rudolf and Blinovsky, Vladimir},
  title   = {Classical Capacity of Classical-Quantum Arbitrarily Varying Channels},
  journal = {IEEE Transactions on Information Theory},
  year    = {2007},
  volume  = {53},
  number  = {2},
  pages   = {526--533},
  month   = feb,
  doi     = {10.1109/TIT.2006.889004}
}

@article{blackwell1960capacities,
  author  = {Blackwell, David and Breiman, Leo and Thomasian, A. J.},
  title   = {The Capacities of Certain Channel Classes Under Random Coding},
  journal = {The Annals of Mathematical Statistics},
  year    = {1960},
  volume  = {31},
  number  = {3},
  pages   = {558--567},
  month   = sep,
  doi     = {10.1214/aoms/1177705783}
}

@article{bbnCompound,
  author  = {Bjelakovi{\'c}, Igor and Boche, Holger and N{\"o}tzel, Janis},
  title   = {Quantum capacity of a class of compound channels},
  journal = {Physical Review A},
  year    = {2008},
  volume  = {78},
  number  = {4},
  pages   = {042331},
  month   = oct,
  doi     = {10.1103/PhysRevA.78.042331}
}

@article{abbnQuantumAVC,
  author  = {Ahlswede, Rudolf and Bjelakovi{\'c}, Igor and Boche, Holger and N{\"o}tzel, Janis},
  title   = {Quantum Capacity under Adversarial Quantum Noise: Arbitrarily Varying Quantum Channels},
  journal = {Communications in Mathematical Physics},
  year    = {2013},
  volume  = {317},
  number  = {1},
  pages   = {103--156},
  month   = jan,
  doi     = {10.1007/s00220-012-1613-x}
}

@inproceedings{noetzel2024data,
  author = {N{\"o}tzel, Janis},
  title = {Data Transmission over a Bosonic Channel under Classical Noise},
  booktitle = {2024 IEEE International Symposium on Information Theory (ISIT)},
  pages = {1227--1232}, year = {2024},
  publisher = {IEEE},
  doi = {10.1109/ISIT57864.2024.10619133}
}

@INPROCEEDINGS{noetzel2026entanglement,
  author={N{\"o}tzel, Janis and Seitz, Florian},
  booktitle={2026 IEEE International Symposium on Information Theory (ISIT)}, 
  title={Entanglement Enabled Data Transmission over an Arbitrarily Varying Channel}, 
  year={2026},
  volume={},
  number={},
  pages={1-6},
  publisher={IEEE},
  doi={10.1109/ISIT62367.2026.11653696}}

@article{Banaszek_2020,
   title={Quantum Limits in Optical Communications},
   volume={38},
   ISSN={1558-2213},
   DOI={10.1109/jlt.2020.2973890},
   number={10},
   journal={Journal of Lightwave Technology},
   publisher={Institute of Electrical and Electronics Engineers (IEEE)},
   author={Banaszek, Konrad and Kunz, Ludwig and Jachura, Micha{\l} and Jarzyna, Marcin},
   year={2020},
   month=May, pages={2741--2754} }

@article{mariGiovanettiHolevoAdditivity,
    author = {Mari, A. and Giovannetti, V. and Holevo, A. S.},
    title = {Quantum state majorization at the output of bosonic {G}aussian channels},
    journal = {Nature Communications},
    year = {2014},
    volume = {5},
    pages = {3826},
    issue = {1},
    doi = {10.1038/ncomms4826}
}

@ARTICLE{holevoQuantumCapacity,
  author={Holevo, A. S.},
  journal={IEEE Transactions on Information Theory}, 
  title={The capacity of the quantum channel with general signal states}, 
  year={1998},
  volume={44},
  number={1},
  pages={269-273},
  doi={10.1109/18.651037}}

@article{ahlswedeColoring,
title = {Coloring hypergraphs: A new approach to multi-user source coding {II}},
author = {Ahlswede, Rudolf},
journal = {Journal of Combinatorics, Information \& System Sciences}, 
pages = {220--268},
volume = {5},
number = {3},
year = {1980},
nolink = {}}

@ARTICLE{ahlswedeAVC-SI,
  author={Ahlswede, Rudolf},
  journal={IEEE Transactions on Information Theory}, 
  title={Arbitrarily varying channels with states sequence known to the sender}, 
  year={1986},
  volume={32},
  number={5},
  pages={621-629},
  doi={10.1109/TIT.1986.1057222}}

@article{opticalQuantumComputing,
    author = {Hasnaoui, Hamza and Limongi, Leonardo and Giordani, Taira and Polacchi, Beatrice and Quaranta, Alberto and Bernard, Martino and Sciarrino, Fabio and Lobino, Mirko},
    title = {Optical quantum computing},
    journal = {Applied Physics Reviews},
    volume = {13},
    number = {3},
    pages = {031306},
    year = {2026},
    doi = {10.1063/5.0308063},
    eprint = {2609.18347},
    archivePrefix = {arXiv}
}

\clearpage
\appendix
\section{Estimates for thermal coding and Gaussian concentration}\label{sec:technical-estimates}

\subsection{Finite-dimensional approximation for thermal coding}\label{sec:finite-thermal-approximation}

Fix $R<C^{\mathrm{th}}(L)$ as in Lemma~\ref{thm:uniform-thermal-coding}. By continuity, choose $0<N'<N_S$ such that $g(\lambda N'+(1-\lambda)L)-g((1-\lambda)L)>R$. Circular Gaussian modulation of coherent amplitudes with variance $N'$ has average output $S_{\lambda N'+(1-\lambda)L}$ at $t=L$. Each individual output is a displacement of $S_{(1-\lambda)L}$ and therefore has entropy $g((1-\lambda)L)$. The difference above is the Holevo information of this modulation.

Replace amplitudes outside a disk by zero and partition the disk into cells, assigning the probability of each cell to one representative amplitude. Coherent states with nearby amplitudes are close in trace distance, which the channel does not increase. Letting the maximal cell diameter tend to zero and then the disk radius tend to infinity, the average outputs converge in trace norm to $S_{\lambda N'+(1-\lambda)L}$ and the mean input energies to $N'$. The mean photon numbers of the average outputs are bounded, so energy-constrained entropy continuity~\cite[Section~IV]{winter2016} gives convergence of their entropies. Each individual output still has entropy $g((1-\lambda)L)$, so a sufficiently fine partition of a sufficiently large disk gives a finite ensemble with $\sum_xp(x)|\alpha_x|^2<N_S$ and $\chi(p,W_L)>R$.

For this ensemble, every $W_t(x)$ with $0\leq t\leq L$ has mean photon number at most $\lambda\max_x|\alpha_x|^2+(1-\lambda)L$. By Markov's inequality, the overflow probability $\Tr[(I-P_J)W_t(x)]$ for the truncation channel $\mathcal Q_J$ is at most $q_J:=\frac{\lambda\max_x|\alpha_x|^2+(1-\lambda)L}{J+1}$. The gentle measurement bound for $P_J$ and the trace of the overflow term $\Tr[(I-P_J)W_t(x)]\ketbra{^>\hspace{-0.3em}J}{^>\hspace{-0.3em}J}$ give
\begin{align}
    \left\|W_t(x)-\mathcal Q_J(W_t(x))\right\|_1\leq 2\sqrt{q_J}+q_J.
\end{align}
The bound holds uniformly in $x$ and $t$, and hence also for the joint states of the classical input register $X$ and the receiver output. These states have the same marginal on $X$, so conditional-entropy continuity for finite $X$~\cite[Lemma~2]{winter2016} gives
\begin{align}
    \sup_{0\leq t\leq L}\left|\chi(p,W_t)-\chi(p,\mathcal Q_J\circ W_t)\right|\longrightarrow0\qquad(J\to\infty).
\end{align}
Since $\inf_{0\leq t\leq L}\chi(p,W_t)>R$, we can fix $J$ such that $\inf_{0\leq t\leq L}\chi(p,\mathcal Q_J\circ W_t)>R$.

\subsection{A uniform exponential moment for Gaussian states}\label{sec:gaussian-exponential-moment}

Fix $\rho\in\mathcal G(E)$ and let $s:=1-e^{-\eta_E}$ with $\eta_E$ as chosen in the proof of Lemma~\ref{thm:gaussian-concentration}. The Husimi density $Q_\rho(\alpha):=\frac{1}{\pi}\bra{\alpha}\rho\ket{\alpha}$ is Gaussian on $\mathbb C\cong\mathbb R^2$~\cite[Sec.~II.E]{weedbrook2012}. Expanding the coherent states in the Fock basis and integrating in polar coordinates, first over the angle and then over the radius, gives
\begin{align}
    \int_{\mathbb C}Q_\rho(\alpha)e^{s|\alpha|^2}\,d^2\alpha
    &=\sum_{m=0}^{\infty}\frac{\bra{m}\rho\ket{m}}{(1-s)^{m+1}}
    =e^{\eta_E}\Tr\left[\rho e^{\eta_E\hat N}\right].
\end{align}
Under $Q_\rho$, the real vector $X=(\operatorname{Re}\alpha,\operatorname{Im}\alpha)^{\mathsf T}$ has mean $\mu$ and covariance $\Sigma$ with $\|\mu\|^2+\Tr[\Sigma]=\mathbb E[\|X\|^2]=\Tr[\hat N\rho]+1\leq E+1$. Thus $s\leq\frac{1}{4(E+1)}$ gives $I_2-2s\Sigma\geq\frac12 I_2$. Completing the square in the Gaussian integral yields
\begin{align}
    \mathbb E\left[e^{s\|X\|^2}\right]=\frac{\exp\left[s\mu^{\mathsf T}(I_2-2s\Sigma)^{-1}\mu\right]}{\sqrt{\det(I_2-2s\Sigma)}}\leq 2e^{2s\|\mu\|^2}\leq 2e^{\frac12}.
\end{align}
Multiplying by $e^{-\eta_E}\leq1$ proves \eqref{eq:gaussian-exponential-moment} uniformly over $\mathcal G(E)$.

\end{document}